\documentclass[aps,pra,reprint,superscriptaddress,amsmath,amssymb,floatfix,longbibliography]{revtex4-2}
\usepackage[T1]{fontenc}
\usepackage[utf8]{inputenc}
\usepackage{graphicx}
\usepackage{bm}
\usepackage{booktabs}
\usepackage{hyperref}
\hypersetup{colorlinks=true,linkcolor=blue,citecolor=blue,urlcolor=blue}
\newcommand{\ket}[1]{\lvert #1\rangle}
\newcommand{\bra}[1]{\langle #1\rvert}

\newcommand{\tr}{\operatorname{Tr}}
\newcommand{\opnorm}[1]{\lVert #1\rVert_{\mathrm{op}}}
\begin{document}
\title{Reconstructing rotational coherence with nonresonant ultrafast pulses: Interferometric suppression of single-population readout bias}
\author{J. Martin Berglund}
\email{jmartin.berglund@if.uaslp.mx}
\affiliation{SECIHTI - Instituto de F\'isica, Universidad Aut\'onoma de San Luis Potos\'i, 78290 San Luis Potos\'i, S.L.P., Mexico}
\author{J.A. Franco-Villafa\~ne}
\email{jofravil@ifisica.uaslp.mx}
\affiliation{SECIHTI - Instituto de F\'isica, Universidad Aut\'onoma de San Luis Potos\'i, 78290 San Luis Potos\'i, S.L.P., Mexico}

\date{December 8, 2026}
\begin{abstract}
Nonresonant ultrafast pulses convert molecular rotational coherence into a measurable state population, but the same broadband interaction transfers population beyond the states whose coherence is sought. We examine the reconstruction of an initially unknown, possibly mixed coherence between $\ket{J=0,m=0}$ and $\ket{J=2,m=0}$ from one state-resolved population recorded in three settings. A calibrated rotor propagator makes this measurement informationally complete even in the presence of laser-induced leakage: leakage alone does not bias ideal tomography. The systematic limitation instead arises when a population detector retains an incompletely characterized response to the leaked rotational states. For a calibrated population-sensitive readout we derive a sharp bound $|\Delta\rho_{02}|\leq G\delta$, where $G$ depends only on the pulse sequence and a single dimensionless tolerance $\delta$ characterizes the residual readout response; no detection efficiency is assigned. Interference between two pulses suppresses the leading $J=2\rightarrow4$ transfer while retaining sensitivity to the initial coherence. In a rigid-rotor calculation using MgH$^+$ to set laboratory scales, a balanced pair of 50-fs Gaussian pulses reduces $G$ from $0.448$ to $0.0196$ relative to an optimized single pulse at a common intrinsic counting-cost ceiling. The mechanism and bound apply to nonresonantly driven linear rigid rotors with nonzero polarizability anisotropy, independently of whether the molecule is neutral or ionic. We distinguish the assumed initial-state support and optical feasibility from claims established by the rotational model.
\end{abstract}
\maketitle

\section{Introduction}\label{sec:introduction}
Coherent rotational motion of cold molecules can be generated and interrogated in complementary ways. Narrowband microwave or Raman transitions address selected levels and are natural tools for state preparation and high-fidelity rotational control, including molecular-ion logic and state-selective manipulation of cold neutral molecules \cite{Chou2017,Martins2025}. A different regime is reached with intense, nonresonant ultrafast optical pulses. Their interaction with the anisotropic molecular polarizability couples several rotational levels within a time short compared with rotational motion. This broadband character is useful for manipulating wave packets without resolving each transition, but makes the measurement problem qualitatively different from that of a spectrally selective rotational qubit. A pulse that maps coherence onto a final population also excites levels outside the selected pair. We ask what can nevertheless be inferred from \emph{only one} final state-resolved population and how the inferred coherence depends on imperfect readout of the other levels.

Rotational-state reconstruction itself is not new. Hasegawa and Ohshima reconstructed the amplitudes and phases of a rotational wave packet in benzene by adding a delayed replica of the excitation pulse and detecting state-resolved population oscillations \cite{Hasegawa2008}. Ueno, Mizuse, and Ohshima reconstructed a unidirectionally rotating CO wave packet from time- and angle-resolved molecular-axis distributions measured by Coulomb-explosion imaging \cite{Ueno2021}. Complementary schemes recover rotational-state information from molecular-axis distributions \cite{Mouritzen2006} or ultrafast diffraction \cite{Zhang2021}; a two-state $J=0,2$ rotational wave packet was prepared and followed in neutral CO \cite{Przystawik2012}. These studies establish the accessibility of rotational phases, but employ either a sequence-dependent set of \emph{state-resolved} populations or richer angular or diffraction data. Here the inverse problem starts with a possibly mixed, \emph{unknown} two-state density matrix and retains just one outcome probability, namely the final $J=0$ population, across three analyzer settings. We do not claim that three measurements suffice to reconstruct an arbitrary multilevel rotational wave packet.

There is also substantial precedent for two-pulse rotational interference. Berglund, Drewsen, and Koch proposed femtosecond wave-packet interferometry in trapped MgH$^+$, using delay-dependent populations of a \emph{specified} initial ensemble to infer molecular polarizability anisotropy \cite{Berglund2015}. Two-pulse Raman control of rotational populations was investigated by Meijer \emph{et al.} \cite{Meijer2007}, selective population transfer by Wu \emph{et al.} \cite{Wu2009}, and, more recently, high-intensity optical-field transfer by Ikeda and Ohshima \cite{Ikeda2026}. Suppression of a transition through interference is therefore not, by itself, the novelty of our work. The new question is how this interference changes the \emph{certifiable error} of a coherence reconstructed with a single, potentially imperfect, population detector.

The distinction between laser-induced leakage and readout bias is central. Provided the \emph{initial} density matrix is supported on the two chosen levels, the final $J=0$ probability is an exactly affine function of its three Bloch components, even if the analyzing pulse populates $J\geq4$. Computing that affine map with the full rotor thus gives unbiased ideal reconstruction. Bias appears if the detector also responds to the leaked levels in a way not accounted for in the inversion. Rather than postulating level-specific efficiencies, we describe the residual response by one calibrated tolerance $\delta$ and prove a worst-case bound $|\Delta\rho_{02}|\leq G\delta$. The analyzer-dependent coefficient $G$ quantifies the benefit of suppressing leakage at comparable ideal statistical sensitivity. This formulation connects the control problem to what an experiment must \emph{calibrate}, without assuming how it implements the final state-resolved detection.

Our derivations use the common $\Delta J=0,\pm2$ polarizability coupling and rigid-rotor energy spacing of a linear molecule. The interference condition and the analytical error bound therefore do not depend on the ionic charge or a particular chemical species. MgH$^+$ is subsequently used to convert dimensionless pulse parameters into duration, intensity, and delay. The assumed restriction of the prepared state to $J=0,2$ and the question of whether the necessary femtosecond intensities preserve a trapped ion are addressed explicitly; neither follows merely from successful numerical propagation in a rigid rotor.

\section{Linear-rotor model and the scope of the initial-state assumption}\label{sec:model}
Let $\ket{J,m}$ denote rotational eigenstates in a specified electronic and vibrational manifold. A linearly polarized optical field defines the quantization axis. For a rigid linear rotor with rotational constant $\widetilde B$ in wavenumbers, the field-free Hamiltonian and its eigenenergies are
\begin{equation}\label{eq:free}
 H_{\mathrm{rot}}=\sum_J \varepsilon_J\ket{J,0}\bra{J,0},\qquad
 \varepsilon_J=hc\widetilde B J(J+1).
\end{equation}
After averaging over a sufficiently off-resonant optical carrier, the anisotropic induced-dipole interaction gives
\begin{equation}\label{eq:H}
 H(t)=H_{\mathrm{rot}}-\hbar\Omega(t)\cos^2\theta,\qquad
 \Omega(t)=\frac{\Delta\alpha\, I(t)}{2\epsilon_0 c\hbar},
\end{equation}
where $I(t)$ is intensity and $\Delta\alpha$ is the effective, SI-unit polarizability anisotropy at the laser frequency. The isotropic contribution produces only a common phase within a fixed rovibrational manifold. Equation~(\ref{eq:H}) is an approximation requiring a carrier detuned from real electronic and vibrational transitions, a sufficiently well-defined polarization, and negligible field-induced loss. The intensity dependence of $\Delta\alpha$ is also neglected. These limitations matter when applying it to a particular molecule.

The angular factor preserves $m$ and connects $J$ only to $J$ and $J\pm2$. Starting from $m=0$ and even $J$, it therefore generates the ladder $J=0,2,4,\ldots$. We abbreviate $\ket{J}\equiv\ket{J,0}$ throughout. The period associated with the two lowest even levels is $T_{02}=2\pi/\omega_{20}$, where $\omega_{J'J}=(\varepsilon_{J'}-\varepsilon_J)/\hbar$. The impulse area, kick operator, and field-free propagation are
\begin{subequations}\label{eq:kicks}
\begin{align}
 P&=\int\!\Omega(t)\,dt,\qquad K(P)=e^{iP\cos^2\theta},\\
 F(t)&=e^{-iH_{\mathrm{rot}}t/\hbar},\\
 U&=K[(1-x)P]F(\tau)K(xP).
\end{align}
\end{subequations}
Here $x$ is the fraction of total kick area in the first pulse and $\tau$ is the separation of the pulse centers. A single-pulse analyzer corresponds to $U=K(P)$. For finite Gaussian pulses, $U$ denotes the exact unitary of Eq.~(\ref{eq:H}) with free phase references fixed at the pulse centers; no impulsive approximation is made in that calculation.

We aim to reconstruct the unknown complex coherence of a \emph{prepared} two-dimensional subspace
\begin{equation}\label{eq:Q}
 Q=\ket{0}\bra{0}+\ket{2}\bra{2},\qquad R=\openone-Q,\qquad Q\rho Q=\rho,
\end{equation}
with $\tr\rho=1$. This support condition is an assumption about the input, not a conclusion of tomography. It can describe a state prepared from a selected rotational ground state through spectrally selective steps (for example, a coherent two-photon Raman coupling or a sequence through an intermediate rotational level), or a specified statistical mixture of states in $Q$. Such initialization is conceptually distinct from the strong nonresonant pulses used \emph{after} preparation as a measurement analyzer. Ground-state cooling alone does not certify a coherent $0$--$2$ input, and a thermal molecular ensemble with appreciable population in other $J$ or $m$ levels cannot be reconstructed by the present three settings. Experiments must characterize or bound that initial preparation error independently; the tolerance $\delta$ introduced below does \emph{not} absorb it. A multilevel input would require further calibrated observables or additional prior information.

\begin{figure}[t]
\includegraphics[width=\columnwidth]{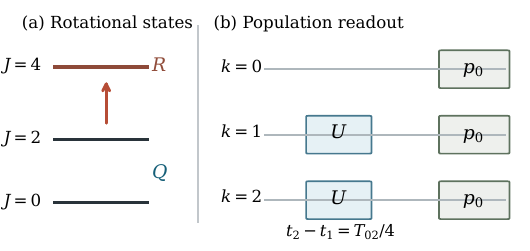}
\caption{Minimal rotational-coherence measurement. (a) The prepared density matrix is supported on $J=0,2$ (projector $Q$); nonresonant analysis pulses can couple $J=2$ to higher even levels (subspace $R$). (b) The same final $J=0$ population is measured directly and after an analyzer $U$ at two waits separated by $T_{02}/4$. The input is independently prepared for each setting. Only the analyzer-generated, not initially present, higher-$J$ population is quantified in the leakage bound.}
\label{fig:scheme}
\end{figure}

\section{Information contained in one final population}\label{sec:observable}
The experiment repeats the same preparation in three settings, illustrated in Fig.~\ref{fig:scheme}. Setting $k=0$ directly measures $\ket0$; settings $k=1,2$ allow field-free evolution for $t_k$, apply the chosen pulse analyzer, and detect the same outcome. We set $U_0=\openone$ and $U_k=UF(t_k)$ for $k=1,2$, choosing $t_2-t_1=T_{02}/4$. The effective logical measurement operators and ideal outcome probabilities are
\begin{equation}\label{eq:effects}
 \Pi_k=QU_k^\dagger\ket0\bra0U_kQ,\qquad
 p_k=\tr(\rho\Pi_k).
\end{equation}
Equation~(\ref{eq:effects}) includes arbitrarily high rotational levels in $U_k$; projecting \emph{only after} propagating yields the exact signal for an input in $Q$. The experimentally accessible quantity is a single final population $p_k$, not the final population difference $p_0-p_2$, which differs from $2p_0-1$ once leakage occurs.

Use $\sigma_3=\ket0\bra0-\ket2\bra2$ and the conventional $\sigma_1,\sigma_2$ in the ordered basis $(\ket0,\ket2)$. The Bloch components $s_i=\tr(\rho\sigma_i)$ determine $\rho_{02}=(s_1-is_2)/2$. Let $u_0=\bra0U\ket0$ and $u_2=\bra0U\ket2$, and define
\begin{equation}\label{eq:mapcoeff}
 v=2|u_0u_2|,\quad b_0=|u_0|^2+|u_2|^2-1,\quad
 b_3=|u_0|^2-|u_2|^2.
\end{equation}
The wait $t_1$ may set the first measured quadrature along $s_1$; a delay of $T_{02}/4$ then provides $s_2$ (with a phase convention absorbed in its sign). The three observables consequently obey the affine relation
\begin{equation}\label{eq:affine}
 2\bm p-\bm 1=\bm b+A\bm s,\qquad
 \bm b=\begin{pmatrix}0\\b_0\\b_0\end{pmatrix},\quad
 A=\begin{pmatrix}0&0&1\\v&0&b_3\\0&v&b_3\end{pmatrix}.
\end{equation}
When $v>0$, $A$ is invertible and three ideal population measurements determine an arbitrary pure or mixed logical input. Neither a perfect equatorial rotation nor absence of laser-induced population transfer to $R$ is required. Leakage may reduce the contrast and hence information per preparation; it is \emph{not}, in itself, an error of the correctly calibrated affine inversion. We now quantify the additional effect of a readout that does not perfectly discriminate the other rotational levels.

\section{Interference-assisted control of leakage}\label{sec:interference}
Define the restriction of the analyzer to the logical subspace and its positive leakage operator,
\begin{equation}\label{eq:leakage}
 V=QUQ\big|_Q,\qquad \mathcal L=\openone_2-V^\dagger V
 =QU^\dagger RUQ\big|_Q.
\end{equation}
For an initial state $\rho$ without an additional wait, $\tr(\rho\mathcal L)$ is the fraction transferred outside $Q$. We use the isotropic-input average $\bar\ell=\tr(\mathcal L)/2$ and worst-case value $\ell_{\max}=\lambda_{\max}(\mathcal L)$. Conjugation by the free wait rotates $\mathcal L$ within $Q$ without changing either quantity.

The dominant escape path starts at $J=2$ and reaches $J=4$. Writing $a_{42}=\bra4\cos^2\theta\ket2$, its leading perturbative amplitude after two pulses is
\begin{equation}\label{eq:ampl}
 \mathcal A_{42}^{(1)}=iP a_{42}[x+(1-x)e^{i\omega_{42}\tau}],
\end{equation}
up to a global phase. Equal areas ($x=1/2$) cancel this amplitude when $\omega_{42}\tau$ is an odd multiple of $\pi$. For a rigid rotor $\omega_{42}/\omega_{20}=7/3$, yielding a particularly useful branch
\begin{equation}\label{eq:tau}
 \tau=\frac{15}{14}T_{02}\simeq1.07143\,T_{02}.
\end{equation}
The undesired $2\rightarrow4$ contributions then interfere destructively, whereas the desired $0\leftrightarrow2$ pathway retains the fraction $|\cos(15\pi/14)|\simeq0.975$ of its coherent first-order amplitude. Earlier cancellation branches, $3T_{02}/14$ and $9T_{02}/14$, retain only $0.782$ and $0.434$ of this amplitude. Thus it is not sufficient merely to cancel leakage: a useful branch must also preserve sensitivity to the input coherence. At small $P$ the first-order leakage amplitude vanishes at the balanced optimum, with the leading residual leakage probability of order $P^4$.

\begin{figure*}[t]
\includegraphics[width=.98\textwidth]{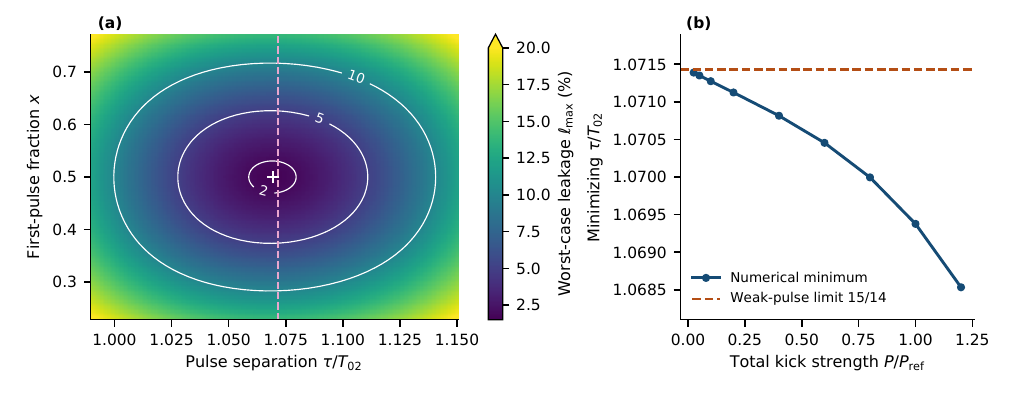}
\caption{Interference in the impulsive rigid rotor. (a) Worst-case loss $\ell_{\max}$ from the prepared $J=0,2$ subspace versus pulse separation and first-pulse area fraction at $P=P_{\mathrm{ref}}$. The contour labels denote percent leakage; the cross marks the balanced local minimum. (b) Delay minimizing $\ell_{\max}$ for balanced pairs as a function of area. The dashed line is the weak-pulse prediction $15T_{02}/14$ from Eq.~(\ref{eq:tau}). These dimensionless results do not specify a molecular species.}
\label{fig:interference}
\end{figure*}

We choose $P_{\mathrm{ref}}=2.67268$ as a reference total kick area, which yields equal final logical populations from $\ket0$ in the two-level impulsive model. The full-rotor balanced minimum occurs near $\tau=1.06938T_{02}$ and $\ell_{\max}=0.01636$. Figure~\ref{fig:interference} shows the dependence on area split, delay, and total strength. The cancellation physics follows only from the rigid-rotor spacings and the $\cos^2\theta$ coupling: it therefore transfers to linear \emph{neutral} as well as ionic molecules within the assumptions of Sec.~\ref{sec:model}.

\begin{table}[t]
\caption{Impulsive reference analyzers at $P=P_{\mathrm{ref}}$ and $\tau=1.06T_{02}$ for pairs. $\bar\ell$ and $\ell_{\max}$ are percentages. The condition number $\kappa_2(A)$ characterizes Eq.~(\ref{eq:affine}), not the response of a particular detector.}
\label{tab:impulsive}
\begin{ruledtabular}
\begin{tabular}{lrrr}
Analyzer & $\bar\ell$ (\%) & $\ell_{\max}$ (\%) & $\kappa_2(A)$\\
\hline
Single pulse &18.44&36.79&1.158\\
Pair, $x=0.6883$ &4.19&8.28&1.074\\
Pair, $x=0.5000$ &1.41&1.93&1.020\\
Pair, $x=0.3117$ &4.19&8.28&1.003\\
\end{tabular}
\end{ruledtabular}
\end{table}

At the fixed delay of Table~\ref{tab:impulsive}, a balanced pair reduces the worst-case leakage from $36.79\%$ to $1.93\%$. Reversing the order of two unequal pulses leaves the singular values of $V$ unchanged, and therefore yields the same $\bar\ell$ and $\ell_{\max}$, but changes the first row $\bra0U$ used by the detector. This explains why the measurement conditioning in the table depends on pulse order even when leakage does not. Optimizing leakage, statistical cost, and tolerance to an imperfect detector are distinct control objectives.

\section{Single-tolerance bound for imperfect population readout}\label{sec:bound}
\subsection{The measurement model and its calibration}
An experimentally realized binary readout is described by a positive effect $M$, with $0\leq M\leq\openone$. Let $r_0$ and $r_2$ denote its calibrated outcome probabilities for the two logical basis states. By relabeling the outcome if necessary, its logical contrast $g=r_0-r_2$ is positive. The raw observed probability in setting $k$ is $y_k=\tr(U_k\rho U_k^\dagger M)$, and the contrast-normalized mean is $q_k=(y_k-r_2)/g$. We define a single dimensionless tolerance $\delta$ by the calibrated normalized measurement residual
\begin{equation}\label{eq:residual}
 E=\frac{M-r_2\openone}{g}-\ket0\bra0,\qquad \opnorm{E}\leq\delta.
\end{equation}
For a population-sensitive readout whose logical block is diagonal and which does not couple coherently between logical and leakage sectors, the residual has the special block structure
\begin{equation}\label{eq:detector}
 E=D,\qquad D=RDR,\qquad \opnorm{D}\leq\delta.
\end{equation}
This additional structure enables a much tighter bound than the generic operator-norm statement. For a detector diagonal in rotational $J$, $\delta$ can be certified by bounding $|r_J-r_2|/g$ for every significantly populated even level $J\geq4$. If its leakage block contains off-diagonal coherences, the whole block norm must be bounded. An arbitrary detector with coherent couplings between $Q$ and $R$ may still obey Eq.~(\ref{eq:residual}), but not Eq.~(\ref{eq:detector}); in that case the general bound below applies. Calibration of $r_0,r_2$ alone is insufficient to certify the full operator bound. No numerical level efficiency is assigned. The laboratory supplies the certified responses and $\delta$ for its readout mechanism.

Positivity of $M$ additionally constrains which values of $D$ are physically attainable. A conservative ceiling from the calibrated logical responses is $\opnorm D\leq \max(r_2,1-r_2)/g$ for a block-diagonal effect. Thus the bound below uses the smaller of a declared tolerance and the physically permitted interval. State-resolved photodissociation, fluorescence-assisted protocols, and other readouts can in principle be compared at the same level of abstraction provided their calibration satisfies Eq.~(\ref{eq:detector}).

\subsection{Sharp worst-case displacement of the coherence}
The error of the normalized probability is $e_k=q_k-p_k$. Since the unpulsed preparation has support in $Q$ and the residual $D$ acts only on $R$, $e_0=0$. Set $\mathcal L_k=F(t_k)^\dagger\mathcal L F(t_k)|_Q$ for the two analysis settings. Equation~(\ref{eq:detector}) implies
\begin{equation}\label{eq:ek}
 |e_k|\leq\delta\,\tr(\rho\mathcal L_k),\quad k=1,2.
\end{equation}
If $\rho_{02}^{\mathrm{lin}}$ is the complex coherence reconstructed by inserting the normalized means $q_k$ into the ideal affine inversion, the two quadratures obey
\begin{equation}\label{eq:err}
 \big|\rho_{02}^{\mathrm{lin}}-\rho_{02}\big|=
 \frac{\sqrt{e_1^2+e_2^2}}{v}.
\end{equation}
This refers to the unconstrained affine estimator. A subsequent positivity projection can change its error and need not saturate the same bound.

Define $d_{\ell}=(\mathcal L_{00}-\mathcal L_{22})/2$ and $h_{\ell}=|\mathcal L_{02}|$. Maximizing Eq.~(\ref{eq:err}) jointly over all initial logical states and residual population responses allowed by Eq.~(\ref{eq:detector}) gives
\begin{subequations}\label{eq:G}
\begin{align}
 \big|\rho_{02}^{\mathrm{lin}}-\rho_{02}\big|&\leq G\delta,\\
 G&=\frac{\sqrt2\,\bar\ell+\sqrt{2d_{\ell}^{2}+h_{\ell}^{2}}}{v}
 \leq\frac{\sqrt{2}\,\ell_{\max}}{v}.
\end{align}
\end{subequations}
The first coefficient is sharp for the stated class of readouts wherever the extremal constant leakage response $D=\delta R$ is compatible with positivity. To verify the maximization, one may express the norm of the two leakage expectations as a maximum over a positive combination of $\mathcal L_1$ and $\mathcal L_2$. The Bloch vectors of these operators have equal longitudinal component $d_{\ell}$, with perpendicular transverse components of magnitude $h_{\ell}$ due to the quarter-period delay. The resulting largest eigenvalue is maximized at equal combination weights, leading to Eq.~(\ref{eq:G}). Thus $G$ is a property of the \emph{analyzer} and the specified three-setting inversion, not of any assumed detector efficiency.

The one-parameter bound has an operational interpretation. If the desired absolute systematic accuracy is $\varepsilon_{\mathrm{sys}}$ and the detector has certified a tolerance $\delta$, the analyzer meets that systematic target whenever $G\delta\leq\varepsilon_{\mathrm{sys}}$. A pulse pair does not have to alter the detector itself: it can reduce $G$ by preventing population from reaching states where the detector's response is least well known.

\begin{figure*}[t]
\includegraphics[width=.98\textwidth]{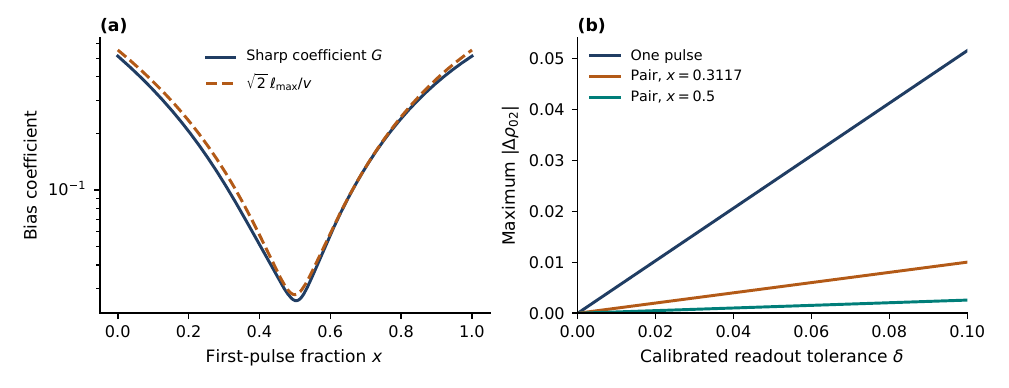}
\caption{Sensitivity to an imperfect population detector in the impulsive model at $P=P_{\mathrm{ref}}$ and $\tau=1.06T_{02}$. (a) Sharp coefficient $G$ from Eq.~(\ref{eq:G}) and the simpler upper estimate $\sqrt{2}\ell_{\max}/v$ versus area split. (b) Maximum systematic displacement $G\delta$ of the affine reconstructed coherence. Curves describe the calibrated population-sensitive readout class in Eq.~(\ref{eq:detector}), not arbitrary coherent $Q$--$R$ detector coupling.}
\label{fig:bias}
\end{figure*}

For the impulsive examples, $G=0.5157$ for one pulse and $0.02586$ for the balanced pair (Fig.~\ref{fig:bias}). Simply weakening the single pulse is not a substitute for an equal-resource comparison: its leakage scales as $P^2$ but its coherence contrast $v$ vanishes linearly in $P$, so the precision per preparation deteriorates. Section~\ref{sec:statistics} imposes a statistical-cost constraint before comparing the optimized biases.

\subsection{What can be said about more general readouts}
If a detector coherently mixes $Q$ with $R$, Eq.~(\ref{eq:ek}) need not hold because leaked amplitudes can interfere with logical amplitudes in the measured signal. A detector-agnostic, although looser, statement follows directly from Eq.~(\ref{eq:residual}): $|q_k-p_k|\leq\delta$ for all three settings, including the unpulsed one. Inverting Eq.~(\ref{eq:affine}) then yields
\begin{equation}\label{eq:generic}
 \big|\rho_{02}^{\mathrm{lin}}-\rho_{02}\big|
 \leq\frac{\sqrt2(1+|b_3|)}{v}\,\delta.
\end{equation}
Both inequalities use the \emph{same} operator tolerance $\delta$ from Eq.~(\ref{eq:residual}); their coefficients differ because Eq.~(\ref{eq:G}) additionally assumes the population-block structure in Eq.~(\ref{eq:detector}). The tighter coefficient must not be applied when that structure is unverified. Stable effective logical effects can also be characterized using trusted probe states, as in detector tomography \cite{Lundeen2009}; doing so changes the required calibration resources rather than invalidating the physics of leakage suppression.

\section{Finite pulses and molecular laboratory scales}\label{sec:finite}
The preceding pulse-pair interference is dimensionless. For a linear rotor with $\Delta\alpha\neq0$, changing the species rescales the timing through $\widetilde B$ and the optical fluence through $\Delta\alpha$; it does not change the rigid-rotor ratio $\omega_{42}/\omega_{20}=7/3$. We use MgH$^+$ only to assign numerical laboratory units, because its rotational-state-resolved photodissociation has been investigated \cite{Hojbjerre2009} and an off-resonant two-pulse rotational interferometer was previously modeled for this ion \cite{Berglund2015}. The chosen constants are $\widetilde B=6.3685\,\mathrm{cm}^{-1}$ in the vibrational ground state and $\Delta\alpha=16.20$ atomic units, the latter matching the static anisotropy employed in the earlier theoretical study and based on electronic-structure modeling \cite{Aymar2009}. They give $T_{02}=872.95\,\mathrm{fs}$. A measurement at a particular carrier wavelength must use or verify the \emph{dynamic} polarizability anisotropy; the numerical values here define the reference model, not a measured optical-frequency material parameter.

For an intensity envelope $I(t)=I_{\mathrm{pk}}\exp[-4\ln2\,(t-t_c)^2/w^2]$, the full width at half maximum of intensity is $w$. A pulse with area $P_j$ requires
\begin{equation}\label{eq:intensity}
 I_{\mathrm{pk}}=\frac{2\epsilon_0 c\hbar P_j}{\Delta\alpha\,w}
 \sqrt{\frac{4\ln 2}{\pi}}.
\end{equation}
With the adopted $\Delta\alpha$, the reference area $P_{\mathrm{ref}}$ corresponds to a fluence of $0.560\,\mathrm{J/cm^2}$ and a single-pulse peak intensity $1.05\times10^{13}\,\mathrm{W/cm^2}$ at $w=50\,\mathrm{fs}$. Two balanced 50-fs pulses require $5.25\times10^{12}\,\mathrm{W/cm^2}$ \emph{per pulse}, assuming their centers are sufficiently separated that their intensities do not overlap appreciably.

This is an optical-field specification, not an experimental feasibility demonstration. A trapped ion is confined on timescales much longer than the pulse, but neither the trapping potential nor a rigid-rotor calculation guarantees survival under the optical field. At intensities of order $10^{13}\,\mathrm{W/cm^2}$ one must check unwanted electronic excitation, multiphoton dissociation or ionization, dynamic Stark shifts, changes in the vibrational distribution, the actual focus, and the recovery of trapped-ion fluorescence or state-selective detection after excitation. The 2015 MgH$^+$ study included a rovibrational comparison for 100-fs pulses and reported candidate intensities of order $10^{12}\,\mathrm{W/cm^2}$ \cite{Berglund2015}; it provides evidence that the basic idea is physically motivated, \emph{not} validation of our 50-fs, higher-area operating point. A definitive feasibility assessment requires a wavelength-specific rovibronic calculation and experimental input on ion survival and pulse delivery. We therefore present the results below as conditional, model-based benchmarks applicable also to suitably chosen neutral molecules.

\begin{figure*}[t]
\includegraphics[width=.98\textwidth]{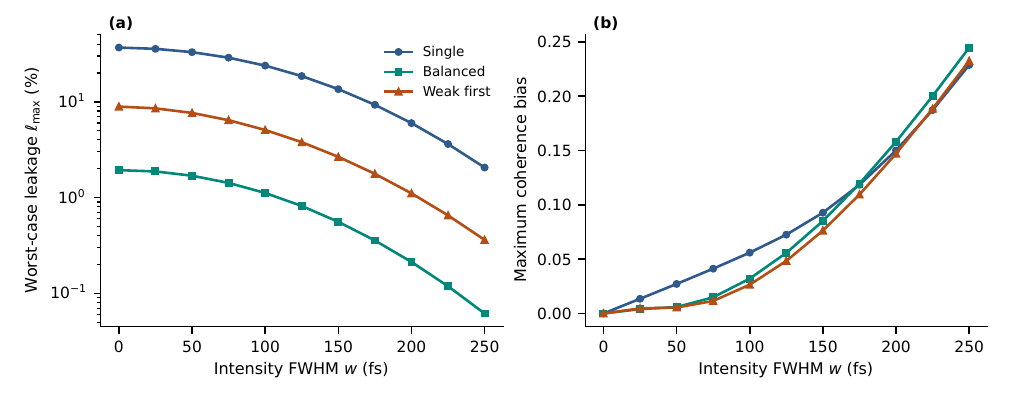}
\caption{Finite-duration rigid-rotor calculations with MgH$^+$ laboratory scales, at fixed area $P=P_{\mathrm{ref}}$. (a) Worst-case leakage $\ell_{\max}$ after one or two Gaussian pulses versus intensity full width at half maximum $w$. (b) Largest coherence error caused \emph{only} by using an impulsive calibration to reconstruct finite-pulse signals. The balanced pair uses $x=0.50$, $\tau=1.06T_{02}$; the weak-first pair uses $x=0.30$, $\tau=1.068T_{02}$. The actual Gaussian calibration is used in the statistical comparisons.}
\label{fig:gaussian}
\end{figure*}

We obtain the finite-width propagator by solving Eq.~(\ref{eq:H}) with the Gaussian intensity profiles, including the free phases referenced to the pulse centers. Figure~\ref{fig:gaussian} compares leakage with the systematic reconstruction error that would be introduced by \emph{incorrectly} using an impulsive transfer matrix for finite-width data. At 50 fs, the worst-case model-mismatch coherence displacement is $0.0272$ for a single reference pulse and $0.00591$ for a balanced pair at $1.06T_{02}$. This error is distinct from $G\delta$: it disappears in the ideal limit if the actual Gaussian propagator is used to calibrate the effective measurement. Small leakage cannot, by itself, justify replacing the finite-width affine map by the impulsive one because a pulse also changes its observation axis and contrast. The finite-pulse calculations propagate both logical input columns in the interaction picture on an even-$J$, $m=0$ basis. In a representative balanced 100-fs case, extending $J_{\max}$ from 24 to 32 and the integration windows from nine to eleven Gaussian standard deviations changed the five lowest output amplitudes by less than $3\times10^{-13}$. This establishes numerical convergence within the assumed rotor model, not an error bound on omitted optical or rovibrational processes.

\section{Equal-resource precision and the competing optimal designs}\label{sec:statistics}
\subsection{Intrinsic information versus actual detector counts}
The $\delta$ bound is a systematic \emph{mean-signal} statement and cannot alone determine the number of preparations needed with a specific imperfect detector. To compare the intrinsic information generated by the analyzers without postulating a detector efficiency, suppose their \emph{ideal} $J=0$ outcomes are sampled as independent binary trials. For this benchmark define $e_{02}$ as the root-mean-square error of the affine estimate of $\rho_{02}$, and $C\equiv Ne_{02}^2$ as its preparation-normalized cost. Choose a specified design ensemble uniform in the Bloch ball, for which each Bloch-coordinate variance is $m_2=1/5$. Allocate a fraction $f_z$ of $N$ preparations to the direct measurement and the remainder equally to the two transverse settings. From Eq.~(\ref{eq:affine}) and binomial counting variance,
\begin{subequations}\label{eq:cost}
\begin{align}
 C&=\frac1{v^2}\left[\frac{W}{1-f_z}+
 \frac{b_3^2(1-m_2)}{2f_z}\right],\\
 W&=1-b_0^2-m_2(v^2+b_3^2).
\end{align}\end{subequations}
The first term captures noise in the quadrature observations; the second is the noise propagated from the direct measurement used to subtract the longitudinal contribution. A lower bound $f_z\geq0.10$ is imposed to reserve a finite fraction for the population component in a complete logical reconstruction. For this design ensemble, $C\geq8/9$, attained by ideal unit-contrast equatorial observations with the stated allocation. Other loss functions, state ensembles, and constraints on $f_z$ give different optima; Eq.~(\ref{eq:cost}) states precisely which benchmark is used here, in the spirit of optimal experiment design \cite{Nunn2010}.

An actual detector has raw probabilities $y_k$, contrast $g$, and $n_k$ independent preparations in setting $k$. Once $r_0,r_2$ are calibrated, its counting contribution to the squared coherence error is
\begin{equation}\label{eq:actualnoise}
 {\mathbb E}|\Delta\rho_{02}|^2_{\mathrm{count}}
 =\sum_{k=0}^{2}\frac{\lVert (A^{-1})_{\perp k}\rVert_2^2}{g^2n_k}
 y_k(1-y_k),
\end{equation}
where $(A^{-1})_{\perp k}$ is the two-component transverse part of column $k$ of $A^{-1}$. Equation~(\ref{eq:actualnoise}) depends on the experimentally determined detector response. Calibration uncertainty in $r_0,r_2$ and covariance between settings require separate propagation. Consequently, the numerical cost $C$ below is \emph{an intrinsic projection-noise benchmark}, not a detector-independent forecast of the number of trapped ions consumed. No unmeasured detection efficiency is assumed.

\subsection{One-pulse and two-pulse comparisons}
For both protocols we require total area $P\leq P_{\mathrm{ref}}$ and peak intensity per pulse no greater than that of the full reference area at $w=50$ fs. A pair may select $0.70\leq\tau/T_{02}\leq2.20$; the last pulse center must lie within $3.2T_{02}$. Both can adjust area, wait phases, and count allocation, and the pair can also adjust its area split. At a common width $w$ each pulse obeys $P_j\leq P_{\mathrm{ref}}w/(50\,\mathrm{fs})$. These are modeling choices that make the comparison reproducible, not a claim of globally optimal pulse shaping.

At $w=50$ fs, the minimum-$C$ single pulse found uses $P=P_{\mathrm{ref}}$ and gives $C=1.04186$. The best pair found has $x=0.3060$, $\tau=1.07433T_{02}$, and $C=0.89053$, within $0.19\%$ of the floor $8/9$. Its advantage in ideal counting cost is modest, corresponding to approximately $2605$ versus $2227$ independently prepared inputs for an illustrative intrinsic target $e_{02}=0.02$. These numbers do not include detector efficiency or calibration preparations. At the same time, the minimum-$C$ weak-first pair still produces appreciable higher-level leakage and is not the optimal configuration for controlling $G$.

To compare the \emph{systematic} bound at comparable precision, impose $C\leq1.05$ at $w=50$ fs and minimize $G$ over the available controls. The optimized single pulse then uses $P=2.63490$ with $G=0.44761$. A balanced pair at $P=P_{\mathrm{ref}}$, $\tau=1.06940T_{02}$ gives $G=0.01962$ with $C=0.91902$. Thus the bound coefficient decreases by a factor $0.44761/0.01962\simeq22.8$ without sacrificing the specified intrinsic counting-cost ceiling. Table~\ref{tab:competing} summarizes the different objective functions. The comparison must not be interpreted as a universal factor for all pulse durations: over a width range $25$--$200$ fs, the best single-pulse coefficient found decreases to $G=0.09687$ at $190.2$ fs, while a feasible balanced pair at $175$ fs gives $G=0.003605$ and $C=1.02276$. The optimization domains and available widths are part of the result.

\begin{table*}[t]
\caption{Different optima for Gaussian analyzers with $w=50$ fs, identical maximum total area and per-pulse peak intensity, and the same intrinsic projection-noise model. $C$ is defined in Eq.~(\ref{eq:cost}); $G$ is the coefficient of the one-tolerance bound in Eq.~(\ref{eq:G}). Values are local numerical optima or explicitly chosen feasible designs within the stated search domain, not global optima over all pulse envelopes.}
\label{tab:competing}
\begin{ruledtabular}
\begin{tabular}{lcccccc}
Design & $P$ & $x$ & $\tau/T_{02}$ & $\ell_{\max}$ & $C$ & $G$\\
\hline
Single pulse, minimum $C$ &2.67268& --- & --- &0.32958&1.04186&0.45759\\
Single pulse, minimum $G$ for $C\leq1.05$&2.63490&---&---&0.32222&1.05000&0.44761\\
Pair, minimum $C$ found&2.67268&0.3060&1.07433&0.07345&0.89053&0.08891\\
Pair, balanced&2.67268&0.5000&1.06940&0.01419&0.91902&0.01962\\
\end{tabular}
\end{ruledtabular}
\end{table*}

\begin{figure*}[t]
\includegraphics[width=.98\textwidth]{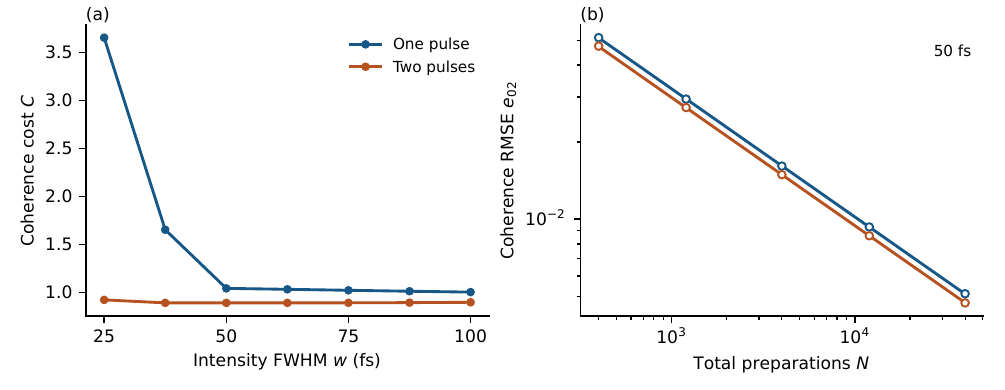}
\caption{Intrinsic ideal-population counting benchmark for Gaussian analyzers. (a) Optimized cost $C$ for one and two pulses on a seven-width grid from $25$ to $100$ fs; lines connect the calculated widths. (b) Predicted coherence rms error $e_{02}=\sqrt{C/N}$ and numerical binomial-count simulations at 50 fs. This does not assume any value for the efficiency or contrast of an experimental detector; the latter enters through Eq.~(\ref{eq:actualnoise}).}
\label{fig:precision}
\end{figure*}

For illustration, if an experiment independently certifies $\delta=0.05$ within Eq.~(\ref{eq:detector}), the balanced 50-fs design has a systematic bound $|\Delta\rho_{02}|\leq9.81\times10^{-4}$, versus $2.24\times10^{-2}$ for the cost-constrained single pulse. Equivalently, to certify $|\Delta\rho_{02}|\leq10^{-3}$, the required tolerances are $\delta\leq0.0510$ and $\delta\leq0.00223$, respectively. These are \emph{conditional specifications}: they are not predicted detector parameters or demonstrations of either experimental readout.

The affine-counting formula was also checked with 24 held-out logical states on four Bloch-ball radii, including pure and mixed states, and $2000$ independent binomial trials per state and count budget. At $N=4000$, the sampled rms coherence errors were $0.01611$ (single) and $0.01492$ (pair), compared with analytical values $0.01614$ and $0.01492$. Positivity-constrained maximum-likelihood estimates from a smaller set of trials yielded rms errors $0.01575$ and $0.01486$. The estimator dependence is expected near the Bloch-sphere boundary. These comparisons validate the intrinsic count benchmark without converting it into an experimental detection forecast.

\section{Discussion and conclusions}\label{sec:discussion}
The physical distinction in this work is not between tomography with and without laser-induced leakage: if the initial density matrix belongs to a known two-dimensional subspace and the final measurement effect is calculated correctly, a one-pulse analyzer already reconstructs its coherence without systematic error. The useful distinction is between a calibrated \emph{logical} analyzer and a measurement whose response to \emph{other} rotational populations is imperfectly known. Under the population-sensitive readout model, a single parameter $\delta$ characterizes the latter uncertainty and a rigorous coefficient $G$ determines how severely it contaminates the reconstructed complex coherence. Balanced pulse pairs suppress $G$ through interference while retaining substantial sensitivity to the desired off-diagonal density-matrix element. Weak-first pairs instead approach the ideal counting-cost floor. These distinct optimal splits explain why leakage minimization and statistical optimization should not be conflated.

Three qualifications delimit the result. First, the input support condition $Q\rho Q=\rho$ must be established by preparation or an independent characterization. The present bound addresses \emph{leakage induced during analysis}; it does not diagnose a prepared thermal distribution over unobserved rotational levels. Second, the sharp bound requires a population-sensitive detector with a calibrated residual response on the accessible leakage space. An arbitrary detector with coherent cross-block sensitivity obeys only the broader residual-calibration bound in Eq.~(\ref{eq:generic}), unless additional calibration is performed. Third, the relative advantage is conditional on pulse duration, fluence, delay accuracy, and the chosen cost metric. For example, a fixed $\pm3$ fs error in the internal separation of the balanced 50-fs pair can cause a worst-case coherence error near $0.0086$ if the nominal analyzer is used for reconstruction, whereas ignored zero-mean timing jitter with $3$ fs rms gives a much smaller average systematic shift, about $0.00017$. An uncalibrated $2\%$ area offset can also produce errors up to $0.0229$ for that pair. Thus suppressing readout bias only helps if the pulse propagator is calibrated with commensurate accuracy.

In the benchmark ion MgH$^+$, the proposed fluence and intensity are sufficiently high that an actual implementation requires a rovibronic, wavelength-dependent validation and experimental evaluation of survival and detection, we make no claim that the optical operating point has already been demonstrated in a trap. More broadly, any linear rotor whose rotational dynamics are described by Eqs.~(\ref{eq:free})--(\ref{eq:H}) has the same dimensionless interference geometry, with its rotational constant and polarizability anisotropy setting the time and fluence scales. This encompasses neutral as well as ionic molecules without presuming that every species satisfies the required optical-detuning and stability conditions.

We therefore identify a general measurement-design principle: \emph{interference can make reconstruction of an unknown rotational coherence from a single state-resolved population insensitive to otherwise poorly characterized population outside the prepared subspace}. The resulting quantitative criterion $G\delta$ separates the analyzer design from the calibration of whichever physical readout is available, while retaining an explicit intrinsic-statistical benchmark. This distinction---rather than the implementation of a narrowband rotational qubit---is the principal result and the proposed motivation for further experiments on ultrafast rotational control.

\begin{acknowledgments}
The authors acknowledge support from the Fundaci\'on Marcos Moshinsky through the C\'atedra Marcos Moshinsky 2025.
\end{acknowledgments}

\bibliography{references}
\end{document}